\documentclass[twocolumn]{aastex701}

\usepackage{wasysym}

\begin{document}

\title{Oxygen Fractionation in Massive Young Stars as a Test of Protoplanetary Inheritance}

\author[0000-0002-9623-5538]{Rachel L. Smith}
\email{rachel.smith@naturalsciences.org}
\affiliation{North Carolina Museum of Natural Sciences, 
11 West Jones Street, 
Raleigh, NC 27601, USA}
\affiliation{Appalachian State University, 
525 Rivers Street, 
Boone, NC 28606}
\affiliation{University of North Carolina at Chapel Hill,
120 East Cameron Avenue,
Phillips Hall,
Chapel Hill, NC 27599}

\author[0000-0001-7552-1562]{Klaus M. Pontoppidan}
\email{}
\affiliation{Jet Propulsion Laboratory, California Institute of Technology, 4800 Oak Grove Drive, Pasadena, CA 91109, USA}

\author[0000-0001-9344-0096]{A. C. A. Boogert}
\email{}
\affiliation{Institute for Astronomy, University of Hawai’i at Manoa, 2680 Woodlawn Drive, Honolulu, HI 96822, USA}

\author[0000-0002-6528-3836]{Curtis DeWitt}
\email{}
\affiliation{Spaces Sciences Institute, Boulder, CO 80301, USA}

\begin{abstract}

We present high-resolution, near-infrared spectroscopy of CO isotopologues ($^{12}$C$^{16}$O, $^{12}$C$^{18}$O, $^{12}$C$^{17}$O, and $^{13}$C$^{16}$O) toward eight massive ($>8\,M_{\odot}$) young stellar objects (MYSOs) using IRTF-iSHELL at $R\sim78\,000$-$88\,000$. We measure precise oxygen isotope ratios and gas temperatures from rovibrational absorption lines to search for signatures of selective CO photodissociation in pre-planetary material. The sample exhibits significant $^{16}$O excesses relative to $^{18}$O and $^{17}$O along a mass-independent fractionation line (slope=$1.24\pm0.23$) in three-isotope space, ruling out mass-dependent fractionation at $3.3\sigma$. Gas temperatures ($\sim$15-200\,K) and kinematics ($|v_{\rm CO}-v_{\rm cloud}|\lesssim 5$\,km\,s$^{-1}$) indicate that the absorbing material traces extended HII-region shells at $\gtrsim10^4$\,au scales rather than bound circumstellar envelopes. Multiple epochs show no significant temporal variability. In the Mon R2 binary system, IRS3, isotope ratios vary by a factor of two over $\sim$700\,au projected separation of the two components, indicating that photoprocessing occurs on $\sim10^3$\,au scales. These results demonstrate that mass-independent oxygen fractionation from CO self-shielding occurs in massive star-forming regions, consistent with models proposing that the Sun formed in a massive cluster and inherited pre-solar isotopic signatures from cloud material processed by nearby massive stars and enriched by supernova fallout.

\end{abstract}


\section{Introduction} \label{sec:intro}
The mechanisms for delivering volatile elements to terrestrial exoplanets, analogous to those responsible for the Earth's atmosphere, are a topic of vigorous discussion \citep{Ronco14, Pontoppidan14a,Altwegg15,Raymond17,Oberg21, Souto26}. Of particular importance are the elements relevant for the emergence of life, such as carbon, oxygen, and nitrogen \citep{Sasselov20,Krijt23}, all of which are depleted by orders of magnitude in the Earth's mantle \citep{Marty12, Bergin15}. Since the molecular composition of primordial volatile reservoirs in the inner solar system is not directly measurable, indirect tracers are used to infer them. One such tracer is isotope fractionation patterns imposed by physicochemical processes in the solar protoplanetary disk, as observed in primitive meteoritic material \citep{Alberede09, Nittler2016}. However, developing a comprehensive understanding of the processes leading to observed meteoritic isotope ratios is challenging, as the evidence is often confounded by multiple alteration processes during the complex formation of the solar system \citep{Braukmuller18,Ito22}. A complementary approach is studying equivalent isotope fractionation patterns in present-day young stars and protoplanetary disks \citep[e.g.,][]{Brittain2005, smith2009, Nomura23}. One key example is the D/H ratio, often used as a tracer of low-temperature ice-gas chemistry potentially inherited by Earth's water, as delivered by bombardment of asteroidal or cometary reservoirs \citep{Ceccarelli14}; various degrees of deuterium enrichment have been observed in protostellar \citep{Aikawa12, Persson14, Slavicinska24} and protoplanetary environments \citep{Qi08,Huang17}. Fractionation patterns in the three stable oxygen isotopes ($^{16}$O, $^{18}$O, and $^{17}$O) are another important tracer of Earth's primordial oxygen reservoirs \citep{clayton1973, Thiemens83} and are the focus of this study.

Young stellar objects (YSOs) in the solar neighborhood ($\lesssim 1$\,kpc) are robust laboratories for exploring pre-planetary chemistry and fractionation processes. Individual low-mass YSOs are direct early solar system analogs, while massive, luminous YSOs trace the larger-scale molecular cloud, providing a measure of the initial chemical conditions for any subsequent low-mass star formation. In the last several decades, high-resolution near-infrared rovibrational spectroscopy of the four most abundant, stable isotopologues of carbon monoxide ($^{12}$C$^{16}$O, $^{12}$C$^{18}$O, $^{12}$C$^{17}$O, and $^{13}$C$^{16}$O) has enabled study of precise carbon and oxygen isotope ratios and a direct astrophysical comparison to meteoritic data, with isotopic variations encoding the chemical history of planet-forming volatiles \citep{Goto2003, Brittain2005, smith2009, smith2015}.

Chemical pathways in protoplanetary systems begin at the parent molecular cloud core and continue evolving in the disk, which receives its organic reservoirs from the surrounding envelope. A long-standing question is the degree to which interstellar and circumstellar chemistry is inherited by planet-forming material versus being chemically reset by high-temperature processing in the inner few au of protoplanetary disks \citep{Visser09, Pontoppidan14a}. While multiple lines of evidence and theory point to significant chemical reset at early stages in inner disk evolution \citep{pontoppidan14b,Eistrup16}, isotope ratios provide an opportunity to connect to the observed reset of the inner solar nebula \citep{Grossman72,Wood93,Dauphas02}.  

Oxygen isotopes are particularly valuable tracers of volatile chemical history in evolving YSOs and protoplanetary disks \citep{Brittain2005, smith2015, Salyk25, Frediani25, Salyk26}. In contrast to terrestrial materials, the relative abundances of $^{16}$O, $^{17}$O, and $^{18}$O in primitive meteorites (carbonaceous chondrites and their calcium-aluminum inclusions) show $^{16}$O-excesses along a mass-independent fractionation line  \citep{clayton1973}. Mass-independence relates to the nearly identical relative differences in $^{16}$O/$^{18}$O and $^{16}$O/$^{17}$O, suggesting changes in $^{16}$O relative to both $^{17}$O and $^{18}$O. This is in contrast to expected mass-dependent trends for oxygen isotopes, where relative changes in $^{16}$O/$^{17}$O are about half those in $^{16}$O/$^{18}$O. The mass-independent trend (slope=1 in three-isotope space) observed in primitive meteorites is one of the most pronounced features of the early solar system.

The leading theory to explain the mass-independent trend observed in primitive solar system materials is the selective UV photodissociation of CO (CO self-shielding) in the molecular cloud pre-dating the formation of the solar nebula \citep{yurimoto2004,krot2020}, or it having occurred in the solar nebula prior to planetesimal formation \citep{lyons2005}. Alternative, less favorable models to explain early solar system oxygen relate to isotopic symmetry \citep{Thiemens83}, and Galactic chemical evolution \citep{Clayton1988, Meyer2008}.

Previous work with infrared, rovibrational spectroscopy of CO for a small number of low-mass YSOs revealed similar mass-independent CO isotopologue ratios, interpreted as signatures of active CO self-shielding in the warm near-disk environment \citep{Brittain2005, smith2009, smith2015}. Suggestions of possible signatures of CO self-shielding in cloud reservoirs have also been discussed in some studies \citep{Scheffer2002, Federman03}. Recently, experiments with gas-phase condensation of hot plasma containing water and CH$_4$ have shown mass-independent oxygen fractionation from a uniform reservoir, providing an alternate explanation for the meteoritic signature if selective photodissociation is ineffective in both pre-solar and solar nebula material \citep{Asset25}. However, this solution requires hot plasma to an extent that may be unrealistic for protoplanetary disks outside the snowline.  

Here, we present precise oxygen isotope ratios in a sample of massive young stellar objects (MYSOs), selected for their deep CO rovibrational absorption bands. The measurements search for signatures of selective photodissociation in pre-stellar material in high-UV massive star-forming regions thought to be analogous to the Sun's birth cluster. A finding of selective photodissociation of CO in pre-stellar material around high-mass stars would suggest that the solar system signature may pre-date the solar nebula's formation. This work also tests models suggesting that the Sun formed in a massive young stellar cluster, based on the abundance of short-lived nuclides in the solar nebula injected from at least one nearby core-collapse supernova \citep{Huss09, Arakawa23}. 

Massive YSOs are bright ($10^4$-$10^5\,L_{\odot}$) and observable with smaller telescopes at longer distances as compared to their low-mass counterparts, enabling observations of more distant star-forming regions. These stars trace sightlines over a wide range of conditions with much higher far-UV (FUV, 6-13.6 eV) fields than those in low-mass star formation regions \citep[$G_0 \gg 100$ at distances $<1$\,pc from each MYSO;][]{Anania25}, and which are primarily responsible for CO photodissociation. 

This study utilized the immersion grating echelle spectrograph (iSHELL) on the NASA Infrared Telescope Facility (IRTF) \citep{rayner22} to obtain high-resolution infrared (2-5\,$\mu$m) spectra for several MYSOs ($>8 M_{\odot}$) that showed deep CO lines. Our analytical approach follows \citet{smith2009}, combining optically thin $^{12}$C$^{16}$O overtone ($v=0-2$) transitions in the $K$-band with fundamental ($v=0-1$) transitions of $^{12}$C$^{18}$O and $^{12}$C$^{17}$O in the $M$-band to limit or avoid line saturation effects, and derive precise isotope ratios. Section \ref{sec:obs} describes the sample of MYSO sightlines, the observational approach, and data reduction methods. Section \ref{sec:methods} describes the methods for measuring CO column densities and isotopologue ratios using the measured absorption lines. We present our results in Section \ref{sec:results} and discuss them in Section \ref{sec:discussion}.

\begin{deluxetable*}{lllllllr}[ht!]
\tablecaption{Properties of the MYSO sample
\label{table:properties}}
\tablehead{
\colhead{Target}     & \colhead{R.A.}    & \colhead{Dec.}    & \colhead{$d$}   & \colhead{$M_*$}       & \colhead{$L_*$}       & \colhead{$R_{\rm GC}$} & References\\
\colhead{}           & \colhead{(J2000)} & \colhead{(J2000)} & \colhead{(pc)}    & \colhead{($M_{\odot}$)} & \colhead{($L_{\odot}$)} & \colhead{(kpc)} & \colhead{}
}
\startdata
Orion BN         & 05 35 14.1  	& $-$05 22 23  & 412   & 7    & $2.5\times 10^3$ & 8.5 & 1   \\
NGC 2024 IRS2    & 05 41 45.8   & $-$01 54 30  & 414   & 15   & $1\times 10^4$   & 8.5 & 2,3 \\
Mon R2 IRS2       & 06 07 45.7   & $-$06 22 50  & 833   & 15   & $5\times 10^3$   & 8.8 & 4   \\
Mon R2 IRS3 (A,B) & 06 07 47.8   & $-$06 22 55  & 833   & 8-15 & $3\times 10^3$   & 8.8 & 5,6 \\
IRAS 19110+1045  & 19 13 22.1	& $+$10 50 53  & 7\,750 & 24   & $8.9\times 10^4$   & 6.1 & 7,8 \\
S140 IRS1        & 22 19 18.3   & $+$63 18 46  & 764   & 11.1 & $8.5\times10^3$  & 8.4 & 9   \\
NGC 7538 IRS1    & 23 13 45.3   & $+$61 28 10  & 2\,650 & 30   & $8\times 10^4$   & 9.4 & 10,11 \\
\hline
\multicolumn{8}{c}{Low-mass YSOs from \citet{smith2009,smith2015}}\\
\hline
HL Tau           & 04 31 38.4   & $+$18 13 58  & 147.3 & 2.14 & 6                & 8.1 & 12,13 \\
Reipurth 50      & 05 40 27.7   & $-$07 27 28  & 414   & 1    & 50               & 8.5 & 14 \\
VV CrA(N)        & 19 03 06.7   & $-$37 12 49  & 156.6 & 0.45 & 0.35             & 8.1 & 15 \\
\enddata
\tablerefs{1: \citet{Tan04}, 2: \citet{Nisini94}, 3: \citet{Terwisga20}, 4: \citet{Jimenez-Serra20}, 5: \citet{Preibisch02}, 6: \citet{Carpenter08}, 7: \citet{Wu14}, 8: \citet{Persi19}, 9: \citet{Maud13}, 10: \citet{Moscadelli09}, 11: \citet{Beuther12}, 12: \citet{Yen17}, 13: \citet{Liu17}, 14: \citet{Gramajo14}, 15: \citet{Sullivan19}}     
\end{deluxetable*}

\begin{deluxetable}{lccl}[ht!]
\tablewidth{0pt}
\tablecaption{Observing Parameters
\label{table:obs_pars}}
\tablehead{
\colhead{Target} & \colhead{Instr.} & \colhead{Range}    & \colhead{Obs. Date} \\
\colhead{}       & \colhead{}       & \colhead{($\mu$m)} & \colhead{(UT)} 
}
\tablecolumns{4}
\startdata
Orion BN         & iSHELL      & $4.52-5.25$ & 2023 Oct 30 \\
                 &             & $2.26-2.55$ & 2023 Oct 30 \\     
NGC 2024 IRS2     & iSHELL      & $4.52-5.25$ & 2019 Nov 10 \\
                 &             & $2.26-2.55$ & 2019 Nov 10 \\
Mon R2 IRS2       & iSHELL      & $4.52-5.25$ & 2019 Nov 10 \\
                 &             &             & 2021 Jan 13 \\
                 &             & $2.26-2.55$ & 2019 Nov 10 \\
                 &             &             & 2021 Jan 13 \\
Mon R2 IRS3       & iSHELL      & $4.52-5.25$ & 2019 Nov 10 \\
                 &             &             & 2021 Jan 13 \\
                 &             & $2.26-2.55$ & 2019 Nov 10 \\
                 &             &             & 2021 Jan 13 \\ 
IRAS 19110+1045  & iSHELL      &$4.52-5.25$  & 2020 Jun 18 \\
                 &             & $2.26-2.55$ & 2020 Jun 18 \\
S140 IRS1        & iSHELL      & $4.52-5.25$ & 2019 Aug 08 \\
                 &             &             & 2020 Jun 18 \\
                 &             & $2.26-2.55$ & 2019 Aug 08 \\
                 &             &             & 2020 Jun 18 \\
NGC 7538 IRS1     & iSHELL      & $4.52-5.25$ & 2019-2021   \\
                 &             & $2.26-2.55$ & 2019-2021   \\
\hline
\multicolumn{3}{c}{Low-mass YSOs from \citet{smith2009,smith2015}}\\
\hline
HL Tau           & CRIRES      & $4.64-4.85$ & 2010 Jan 30 \\
                 &             & $2.37-2.40$ & 2010 Jan 28 \\
Reipurth 50      & CRIRES      & $4.64-4.90$ & 2007 Oct 11 \\
                 &             & $2.34-2.40$ & 2007 Oct 17 \\
VV CrA N         & CRIRES      & $4.70-4.81$ & 2007 Aug 31 \\
                 &             & $2.34-2.40$ & 2007 Aug 31 \\
\enddata
\end{deluxetable}

\section{Observations}
\label{sec:obs}
\subsection{Target selection}
Massive YSO targets (Table \ref{table:properties}) are nearby, well-studied high-luminosity targets ($L_*\ge 10^3 L_{\odot}$) consistent with FUV-bright young O or B stars. We selected YSOs with known strong absorption from narrow CO ro-vibrational lines, enabling high-precision isotopologue measurements. Targets could not be so extinguished that their $K$-band continuum was too weak to measure $^{12}$CO column densities via the $v=0-2$ overtone transitions at 2.4\,$\mu$m. The targets are generally the dominant source in an associated HII region, and the observed sightlines likely probe a wide range of gas temperature and FUV field conditions. 

The three MYSOs in Mon R2 and MYSO, S140 IRS1, were each observed in multiple epochs separated by more than one year, which enables us to show consistency with reported errors in isotopologue column densities and their derived ratios ($\lesssim 2\sigma$ variation).
 
\subsubsection{Orion BN}
\label{sec:bn}
The Becklin-Neugebauer object in Orion (Orion BN) is one of the nearest, most well-studied MYSOs, located in Orion Molecular Core I (OMC1) behind the Orion Nebula. Orion BN has an unusual, flat spectral energy distribution, dominating in the region out to 10\,$\mu$m, but not at longer wavelengths where other massive stars dominate \citep{Buizer12}. Orion BN likely originated in the Trapezium cluster, making it dynamically unrelated to bright targets in its current vicinity \citep{Tan04}. Characterized as a "runaway star", it has a very high velocity ($\sim29$ km s$^{-1}$) relative to surrounding stars, about an order of magnitude faster than non-runaway YSOs; it has been proposed that Orion BN underwent an ejection event about 500 years ago from dynamical interaction with at least four other massive protostars \citep{Zapata2009, Bally2017, Luhman2017}.  The sightline distances to apparent nearby targets are uncertain, so the local FUV field may be dominated by Orion BN itself. As the line of sight toward Orion BN intersects three different velocity components, as traced by water \citep{Indriolo2018}, we observe all three in our line profile (Figure \ref{fig:cloud}). However, the components are well-separated, and we base our isotopologue measurements on the component at the cloud velocity (8\,km\,s$^{-1}$).

\subsubsection{NGC 2024 IRS 2}
This YSO is the dominant infrared source in NGC 2024 (the Flame Nebula), associated with the Orion complex. While luminous, the target is highly embedded, and the proximate MYSO IRS 2b ($\sim$ 2000\,au projected distance) is thought to be the primary ionizing source of NGC 2024 \citep{Bik03}. Consequently, the CO material probed by our spectra is likely exposed to photodissociating radiation from both internal and external sources.  

\subsubsection{Mon R2 IRS 2 and 3}
This study includes three sightlines in the Monoceros R2 (Mon R2) star-forming region. At $\sim 830\,$pc, Mon R2 is one of the closest massive star-forming regions, and encompasses a chain of distinct HII regions \citep{Carpenter08}; the "R2" designation refers to the optically brightest HII region. The cloud mass of Mon R2 has been estimated at $1.2\times10^5\,M_{\odot}$ \citep{Lewis22}, comparable to the Orion A and B clouds combined. IRS 2 and IRS 3 are the brightest 2-5\,$\mu$m targets in the Mon R2 core, separated by a projected distance of $30\arcsec\sim 0.12$\,pc. IRS3 itself is a near-equal mass binary with a separation of $0.87\arcsec=722$\,au$=0.003$\,pc \citep{Fuente21}. We present CO isotopologue ratios for both IRS 3A and IRS 3B, as well as IRS 2, thus tracing fractionation structure on scales from 0.003 to 0.12\,pc.

\subsubsection{IRAS 19110+1045}
 IRAS 19110+1045 (G45.12+0.13) is the most distant($\sim$8\,kpc) from the Sun of our MYSOs, roughly toward to the Galactic center, but is still located within 2\,kpc of the solar circle ($R\rm_{GC}\sim6$ kpc). Thus, we assume near-solar isotopic composition in this region. The target itself is a well-known, high-luminosity MYSO at the center of an ultra-compact HII region. In the mid-infrared, IRAS 19110-1045 consists of at least individual three MYSOs within 5\arcsec \citep{Persi19}; we report observations of the brightest component (A).

\subsubsection{S140 IRS 1}
S140 is a star-forming region associated with the larger L1204 molecular cloud at a distance of 764\,pc. The energy input into S140 is dominated by a single MYSO, IRS 1, which also powers a large pc-scale outflow \citep{Blair78,Minchin93}. The S140 core is illuminated by FUV radiation both internally from IRS 1, and externally from the B0V star HD211880, leading to a high FUV field ranging from $G_0 = 47$ up to $3.9\times 10^6$, estimated using modeling of the [CII] emission line \citep{Dedes10}.

\subsubsection{NGC 7538 IRS 1}
This well-studied, high-mass, young O6 star has been observed to be a binary with 430\,au separation \citep{Beuther17}. IRS 1 is part of a cluster of at least 11 young massive stars, indicating that strong external FUV sources drive photochemistry in an extended region. We note that our observations did not resolve the binary components for this sightline.

\subsection{Observing procedure}
We used the cross-dispersed iSHELL echelle modes $K3$ (2.26-2.55 $\mu$m) and $M1$ (4.52-5.25 $\mu$m) with a 0.375 arcsec-wide slit, yielding resolving powers of $R=78\,100\pm1000$ and $R=88\,100\pm2000$ in the $K$-band and $M$-band, corresponding to $\sim3.8$ and $\sim3.4$ kms$^{-1}$, respectively \citep{rayner22}. By comparison, the three low-mass targets from \citep{smith2015} were observed with VLT-CRIRES at $R\sim95\,000$. 

\begin{figure*}[ht!]
\includegraphics[width=1\linewidth]{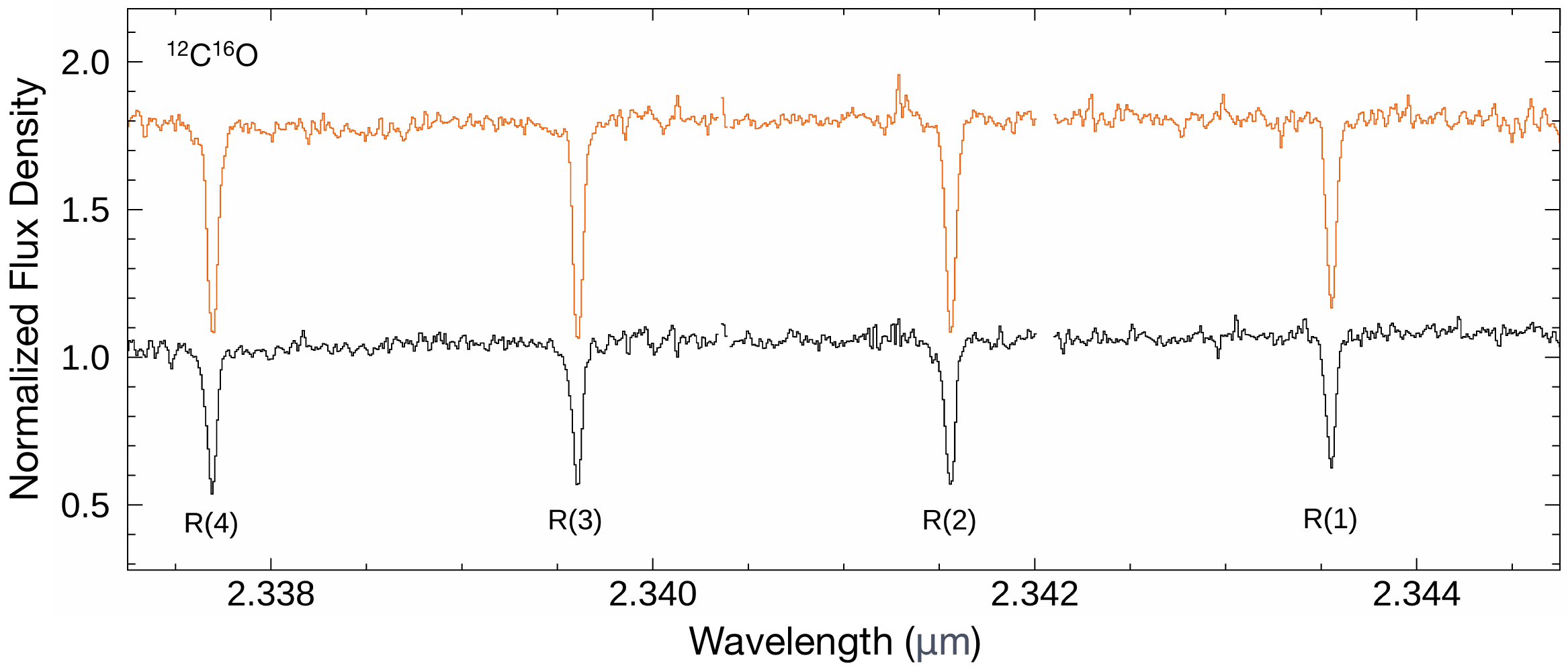}
\caption{Zoom of binary Mon R2 IRS3 (A,B) from the 2021 epoch, showing selected $^{12}$C$^{16}$O isotopologues in the $K$-band, observed with IRTF-iSHELL. Component (A) is shown in black and component (B) in orange, normalized to flux densities of $\sim1.0$ and $\sim1.8$, respectively}
\label{fig:spectra4}
\end{figure*}

\begin{figure*}[ht!]
\includegraphics[width=1\linewidth]{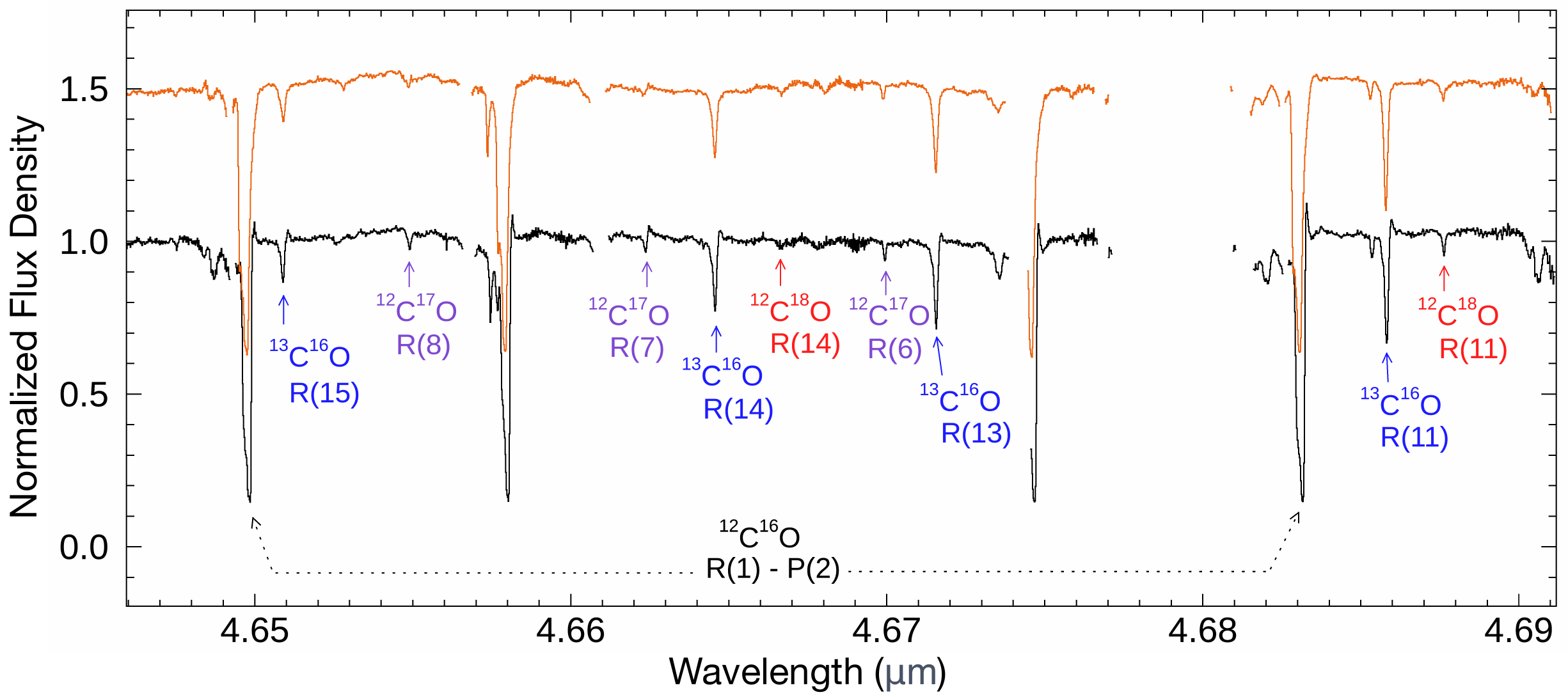}
\caption{Zoom of binary Mon R2 IRS3 (A,B) from the 2021 epoch, showing selected CO isotopologues in the $M$-band, observed with IRTF-iSHELL. Component (A) is in black, normalized at 1.0 flux density, and component (B) is in orange, normalized at 1.5. The saturated $^{12}$C$^{16}$O lines in the $M$-band are noted but were not used in the analysis.}
\label{fig:spectra3}
\end{figure*}

In the $M$-band, the telescope was nodded along the $15\arcsec$ long-slit and the resulting spectra were subtracted pairwise to remove thermal background emission. The $K$-band mode has a $5\arcsec$ long slit, with negligible thermal background emission at high spectral resolving power; thus, the telescope was not nodded, but rather, the array dark current was subtracted using dark current images taken the morning following observations.  

\begin{deluxetable*}{llcccc}[ht!]
\tablecaption{Intrinsic Line Widths\tablenotemark{a,}\tablenotemark{b} and Optical Depth Ranges\tablenotemark{a,}\tablenotemark{b} 
\label{table:tau}}
\tablehead{
\colhead{Target} & \colhead{$\gamma_{\rm intrinsic}$\,(M,K)}    & \colhead{$\tau$ ($^{12}$C$^{16}$O)} & \colhead{$\tau$ ($^{12}$C$^{18}$O)} & \colhead{$\tau$ ($^{12}$C$^{17}$O)} & \colhead{$\tau$ ($^{13}$C$^{16}$O)}\\
\colhead{}       & \colhead{(km s$^{-1}$)} & \colhead{$\upsilon=(2-0)$}          & \colhead{$\upsilon=(1-0)$}          & \colhead{$\upsilon=(1-0)$}          & \colhead{$\upsilon=(1-0)$}
}
\startdata
Orion BN                       & $6.67\pm0.12, 0.09$  &$0.04-0.69$   &$0.06-0.25$   &$0.02-0.06$ &$0.12-2.15$  \\
NGC 2024 IRS2\tablenotemark{c} & $2.02\pm0.14, 0.12$  & $0.12-1.40$  &$0.11-0.44$   &$0.07-0.22$ &$0.70-1.97$  \\
Mon R2 IRS2 (2019)              & $2.63\pm0.12, 0.07$  & $0.20-3.70$  &$0.37-0.93$   &$0.09-0.19$ &$0.12-12.8$  \\
Mon R2 IRS2 (2021)              & $2.68\pm0.09, 0.07$  & $0.21-3.28$  &$0.24-0.69$   &$0.03-0.10$ &$0.11-9.81$  \\
Mon R2 IRS3 A (2019)           & $4.72\pm0.14, 0.09$  & $0.40-0.82$  &$0.04-0.41$   &$0.06-0.11$ &$0.10-2.81$  \\
Mon R2 IRS3 B (2019)            & $5.17\pm0.16, 0.09$  & $0.23-1.34$  &$0.06-0.32$   &$0.03-0.08$ &$0.25-3.12$  \\
Mon R2 IRS3 A (2021)            & $5.19\pm0.16, 0.09$  & $0.14-0.80$  &$0.08-0.31$   &$0.05-0.09$ &$0.14-2.13$  \\
Mon R2 IRS3 B (2021)            & $5.78\pm0.23, 0.16$  & $0.16-1.18$  &$0.15-0.26$   &$0.06-0.07$ &$0.06-2.40$  \\
IRAS 19110+1045                & $2.91\pm0.16, 0.12$  &$0.41-2.20$   &$0.44-1.07$   &$0.11-0.29$ &$1.52-5.77$  \\
S140 IRS1 (2019)               & $2.89\pm0.09, 0.07$  & $0.17-2.31$  &$0.05-0.44$   &$0.06-0.14$ &$0.14-6.75$  \\
S140 IRS1 (2020)               & $3.24\pm0.09, 0.07$  & $0.16-1.97$  &$0.05-0.40$   &$0.04-0.12$ &$0.48-3.86$  \\
NGC 7538 IRS1\tablenotemark{d} & $3.50\pm0.12, 0.07$  & $0.10-2.33$  &$0.02-0.53$   &$0.04-0.07$ &$0.06-1.35$  \\
HL Tau\tablenotemark{e}        & $2.63\pm0.05, 0.05$  & $0.03-0.99$  &$0.08-0.31$   &$0.02-0.05$ &$0.04-2.90$  \\
Reipurth 50\tablenotemark{e}   & $3.08\pm0.02, 0.02$  & $0.22-1.37$  &$0.03-0.71$   &$0.04-0.14$ &$0.34-2.83$  \\
VV CrA(N)\tablenotemark{e}     & $4.28\pm0.07, 0.07$  & $0.06-0.57$  &$0.09-0.17$   &$0.02-0.04$ &$0.57-1.32$  \\
\enddata
\tablecomments{$^a$ Intrinsic line width (FWHM) deconvolved from the iSHELL instrumental broadening; $^b$ $1\sigma$ errors for M and K bands, respectively; $^c$ Line widths derived from $^{12}$C$^{18}$O and $^{12}$C$^{16}$O lines; $^d$ Spectra averaged over multiple epochs; $^e$ \citet{smith2015}.}
\end{deluxetable*}

\subsection{Data reduction}

The iSHELL spectra were reduced using the standard method with Spextool version 5.0.3 \citep{cushing04}. Arc lamp lines were used for wavelength calibration in the $K$-band, and telluric emission lines for the $M$-band. Flat-field lamp images were observed at least every hour to limit residual fringes. To detect weak CO isotopologue lines in the $M$-band, additional flat-field images were observed to achieve signal-to-noise values $\ge 600$.

The blaze function for each echelle order was removed using spectra extracted from flat-fields. To correct for telluric transmission, we fit atmospheric models generated with the Planetary Spectrum Generator (PSG; \citealt{villanueva18}) to extracted spectra using Spextool $\beta$ version 0.0.5 of {\tt Xtellcor\_model}. The telluric correction was satisfactory over most observed spectral ranges, except near deep atmospheric lines (this did not affect the analysis), with the precision of the telluric correction depending on the atmospheric species. We masked spectral regions with transmission less than the following values: For the $M$-band, H$_2$O $<60$\%, CO$_2<50$\%, N$_2$O$<30$\%, CO$<15$\%. The species O$_3$ is a significant source of telluric residuals near $4.75\,\mu$m that cannot be removed with a simple cutoff mask, and some residuals from O$_3$ remain visible in the spectra. In the $K$-band, telluric interference is primarily due to H$_2$O, N$_2$O, CO, and CH$_4$, but only H$_2$O consistently causes defects after division. Thus, we applied a 60\% H$_2$O transmission cutoff to the $K$-band spectra. We did not scale the spectra to an absolute flux calibration standard since absorption line equivalent widths are insensitive to flux scaling.

For NGC 7538 IRS1, individual epochs of $M$-band data did not reach sufficient S/N to reliably measure C$^{17}$O. We co-added data from six separate observing nights by shifting each spectrum to the Local Standard of Rest (LSR) frame and interpolating to a common wavelength grid, then calculating the weighted mean using pipeline-provided uncertainty values. The six-night combined spectrum increased S/N by a factor of 2 compared to a single night, and enabled an oxygen analysis of this target in three-isotope space. 

Reduced IRTF-iSHELL spectra for all MYSOs in this study can be found in the Appendix (Figures \ref{fig:spectra1} and \ref{fig:spectra2}). Zoomed-in example spectra with representative isotopologues are shown for $K$- and $M$-bands in Figures \ref{fig:spectra4} and \ref{fig:spectra3}, respectively, for binary Mon R2 IRS3 (A,B).

\subsection{Archival CRIRES measurements in low-mass YSOs and disks}
Archival cryogenic infrared echelle spectrograph (CRIRES) data for low-mass YSOs (HL Tau, Reipurth 50, and VV CrA N) are included with the new MYSO observations, as they presented with uniquely rich CO forests and yielded robust isotope ratios. These data were obtained as part of a European Southern Observatory Large Program \citep{pontoppidan2011} to observe $\sim100$ YSOs and protoplanetary disks at high resolving power ($R\sim95\,000$; $\sim3.2$ kms$^{-1}$). These analyses are described in \cite{smith2009,smith2015}, and the combination of low- and high-mass YSOs comprises our complete data set. 

\begin{deluxetable*}{llllll}[ht]
\tablecaption{CO temperatures derived from rotational analysis
\label{table:t_rots}}
\tablehead{
\colhead{Target} & \colhead{$T_{\rm ex}$($^{12}$C$^{16}$O)} & \colhead{$T_{\rm ex}$($^{12}$C$^{18}$O)} & \colhead{$T_{\rm ex}$($^{12}$C$^{17}$O)} & \colhead{$T_{\rm ex}$($^{13}$C$^{16}$O)} & \colhead{Component}\\
\colhead{}       & \colhead{(K)}                            & \colhead{(K)}                            & \colhead{(K)}                            & \colhead{(K)}
}
\startdata
Orion BN                       & $145\pm1$   & $88\pm6$    & $105\pm4$  & $111\pm1$   & single/warm \\
NGC 2024 IRS2                  & $52\pm1$  & $26\pm1$    & $26\pm1$   & $41\pm1$    & single/cold \\
Mon R2 IRS2 (2019)              & $87\pm6$    & ...         & ...        & $65\pm1$    & warm        \\
Mon R2 IRS2 (2019)              & $28\pm2$    & $35\pm2$    & $34\pm1$   & $15\pm1$    & cold        \\
Mon R2 IRS2 (2021)              & $90\pm7$    & ...         & ...        & $67\pm1$    & warm        \\
Mon R2 IRS2 (2021)              & $28\pm2$    & $35\pm1$    & $35\pm1$   & $17\pm1$    & cold        \\
Mon R2 IRS3 A (2019)            & $122\pm10$  & $178\pm4$   & $140\pm3$  & $223\pm2$   & warm        \\
Mon R2 IRS3 A (2019)            & $17\pm3$    & $48\pm5$    & ...        & $25\pm1$    & cold        \\
Mon R2 IRS3 B (2019)            & $161\pm5$   & $121\pm2$   & $117\pm5$  & $147\pm1$   & warm        \\
Mon R2 IRS3 B (2019)            & $35\pm3$    & ...         & ...        & $25\pm1$    & cold        \\
Mon R2 IRS3 A (2021)            & $142\pm6$   & $141\pm3$   & $165\pm7$  & $221\pm4$   & warm        \\
Mon R2 IRS3 A (2021)            & $31\pm2$    & ...\tablenotemark{b}         & ...        & $23\pm1$    & cold        \\
Mon R2 IRS3 B (2021)            & $144\pm4$   & $103\pm6$   & $121\pm18$ & $195\pm4$   & warm        \\
Mon R2 IRS3 B (2021)            & $34\pm4$    & ...         & ...        & $34\pm2$    & cold        \\
IRAS 19110+1045                & $74\pm3$    & $52\pm2$    & $47\pm3$   & $55\pm2$    & single/cold \\
S140 IRS1 (2019)               & $96\pm0.4$  & $102\pm1$   & $66\pm2$   & $108\pm0.4$ & single/warm \\
S140 IRS1 (2020)               & $101\pm0.5$ & $101\pm0.8$ & $80\pm2$   & $104\pm1$   & single/warm \\
NGC 7538 IRS1\tablenotemark{a} & $200\pm3$   & $186\pm3$   & $140\pm8$  & $204\pm2$   & warm        \\
NGC 7538 IRS1\tablenotemark{a} & $40\pm1$    & $25\pm1$    & ...        & ...         & cold        \\
\hline
\multicolumn{6}{c}{Low-mass YSOs from \citet{smith2009,smith2015}}\\
\hline
HL Tau                         & $91\pm1$    & $89\pm6$    & $109\pm17$ & $97\pm1$    & warm        \\
HL Tau                         & $24\pm1$    & $25\pm3$    & $19\pm5$   & $18\pm1$    & cold        \\
Reipurth 50                    & $148\pm8$   & $149\pm1$   & $112\pm3$  & $204\pm1$   & warm        \\
Reipurth 50                    & $20\pm3$    & $21\pm1$    & $14\pm1$   & $16\pm1$    & cold        \\
VV CrA(N)                      & $249\pm2$   & $179\pm5$   & $207\pm39$ & $255\pm8$   & warm        \\
VV CrA(N)                      & $14\pm1$    & $6\pm1$     & $13\pm3$   & $14\pm1$    & cold        \\
\enddata
\tablecomments{All errors are $1\sigma$. \tablenotemark{a} Combined epochs. \tablenotemark{b} Cold temperature lines are too few and poorly constrained to produce a reliable measurement.}
\end{deluxetable*}

\section{Analysis}
\label{sec:methods}
\subsection{Individual line fits}
\label{sec:individual}
Column densities and integrated gas temperatures were retrieved for each isotopologue in the absorbing CO gas using methods and code based on \citet{smith2009,smith2015}. We fit the main CO components of individual lines with Gaussian profiles and a linear continuum. Rare isotopologues were measured using fundamental transitions in the $M$-band, whereas the main $^{12}$C$^{16}$O isotopologue was measured using the weaker overtone transitions in the $K$-band. This method mitigates optical depth effects when comparing column densities from isotopologues with very different abundances. The comparison assumes that the $K$-band and $M$-band sources have intrinsic shapes sufficiently similar to trace essentially identical sightlines. This is a reasonable assumption since the distance to the absorbing material is much larger than the intrinsic physical sizes of the source emitting regions between 2-5\,$\mu$m. Specifically, the absorption is likely from distances of 1\,000--40\,000\,au (Section \ref{sec:location}), compared to intrinsic source sizes of 1-10\,au for typical MYSOs \citep{Koumpia21}.

Gaussian models with a linear continuum were convolved with the instrumental broadening of iSHELL (M: $88\,100 \pm2\,000$ or 3.4~km~s$^{-1}$; K: $78\,100 \pm1\,000$ or 3.8~km~s$^{-1}$) prior to fitting, assuming the Gaussian line spread function: $\gamma_{\rm obs}^2 = \gamma_{\rm instrumental}^2+\gamma_{\rm intrinsic}^2$ (FWHM). The resolving power is sufficiently high to partially resolve the intrinsic line profiles ($\gamma_{\rm intrinsic} \sim \gamma_{\rm instrumental}$), enabling a direct calculation of the FWHM and optical depths for each spectral line. For each target, we used the most mid-range optically thin isotopologue, $^{12}$C$^{18}$O, and if needed, the optically thin $^{12}$C$^{16}$O, to derive $\gamma_{\rm intrinsic}$ (related to the Doppler velocity dispersion, $b$, by $\gamma_{\rm intrinsic}=2\sqrt{\ln{2}}b$). For each target, the calculated weighted mean of the FWHM was fixed in the fits of individual optical depths ($\tau_0$) and line centers for all spectral lines. Level column densities for each transition ($N_{J}$) were computed from line optical depths, widths, and oscillator strengths \citep[see][for details]{smith2009}. 

We used the Levenberg-Marquardt least-squares algorithm, as implemented in the IDL MPFIT package \citep{Markwardt09}, to fit each absorption line profile, producing best-fit parameters for optical depth ($\tau_0$), FWHM, line centers, and associated $1\sigma$ errors. All spectral lines were fit using the single, fixed FWHM from the optically thin subset. It is reasonable to assume that $\gamma_{\rm intrinsic}$ is independent of isotopologue or transition because thermal broadening is an insignificant contributor to the total intrinsic width. Specifically, a temperature range of 20-200\,K corresponds to thermal broadening of 0.077-0.242\,km\,s$^{-1}$ for $^{12}$C$^{16}$O, compared to measured widths of 1-4\,km\,s$^{-1}$. While most lines are optically thin, a few are moderately optically thick ($\tau\sim 1$-$2$, Table \ref{table:tau}). However, since the lines are spectrally resolved, the fits gracefully handle the higher optical depth. Further, errors on individual lines are propagated by the least-squares fit to account for the lower signal-to-noise of the most optically thick lines.

The measured $\gamma_{\rm intrinsic}$ and optical depth ranges for each isotopologue and target are provided in Table \ref{table:tau}. Individual lines are fit close to the continuum, and as such any red-shifted emission components did not affect the fits to the absorption lines used in the analysis.

\begin{deluxetable*}{llllll}[ht]
\tablecaption{Column Densities and Isotopologue Ratios
\label{table:cols}}
\tablehead{
\colhead{Target} & \colhead{Component\tablenotemark{a}} & \colhead{$N$($^{12}$C$^{16}$O)} & \colhead{[$^{12}$C$^{16}$O]/[$^{12}$C$^{18}$O]} & \colhead{[$^{12}$C$^{16}$O]/[$^{12}$C$^{17}$O]} & \colhead{[$^{12}$C$^{16}$O]/[$^{13}$C$^{16}$O]}\\
\colhead{}       & \colhead{}                           & \colhead{($10^{18}$ cm$^{-2}$)} & \colhead{}                                      & \colhead{}                                      & \colhead{}
}
\startdata
Orion BN                       & warm  & $6.25\pm0.07$ & $1169\pm44$ &$3328\pm148$ &$89\pm2$  \\
NGC 2024 IRS2                  & cold  & $5.53\pm0.13$ & $916\pm54$  &$2858\pm205$ &$179\pm9$  \\
Mon R2 IRS2 (2019)              & warm  & $6.82\pm1.10$ & ...         &... &$132\pm23$  \\
Mon R2 IRS2 (2019)              & cold  & $8.34\pm0.32$ & $718\pm35$\tablenotemark{b}  &$3007\pm162$\tablenotemark{b} &$61\pm5$ \\
Mon R2 IRS2 (2021)              & warm  & $6.14\pm1.14$ & ...         &... &$129\pm25$  \\
Mon R2 IRS2 (2021)              & cold  & $7.85\pm0.38$ & $727\pm35$\tablenotemark{b}  &$2872\pm203$\tablenotemark{b} &$78\pm5$ \\
Mon R2 IRS3 A (2019)            & warm  & $9.20\pm0.75$ & $523\pm50$  &$1500\pm126$\tablenotemark{c}  &$100\pm8$ \\
Mon R2 IRS3 A (2019)            & cold  & $1.37\pm0.10$ & $306\pm30$  &... &$30\pm3$  \\
Mon R2 IRS3 B (2019)            & warm  & $16.0\pm0.78$ & $857\pm44$\tablenotemark{c}   &$3733\pm267$\tablenotemark{c}   &$126\pm7$  \\
Mon R2 IRS3 B (2019)            & cold  & $3.93\pm0.18$ & ...   &... &$96\pm5$  \\
Mon R2 IRS3 A (2021)            & warm  & $8.78\pm0.55$ & $465\pm33$\tablenotemark{d}  &$1446\pm106$\tablenotemark{c} &$112\pm8$  \\
Mon R2 IRS3 A (2021)            & cold  & $2.60\pm0.12$ & ...\tablenotemark{e}   &... &$58\pm3$  \\
Mon R2 IRS3 B (2021)            & warm  & $16.6\pm0.90$ & $1045\pm67$\tablenotemark{c}   &$3595\pm412$\tablenotemark{c} &$187\pm13$  \\
Mon R2 IRS3 B (2021)            & cold  & $3.32\pm0.22$ & ...   &... &$55\pm4$  \\
IRAS 19110+1045                & warm  & $13.3\pm0.71$ & $606\pm40$   &$1826\pm158$ &$93\pm7$  \\
S140 IRS1 (2019)               & warm  & $15.3\pm0.11$  & $1045\pm16$   &$4460\pm155$  &$89\pm1$  \\
S140 IRS1 (2020)               & warm  & $14.7\pm0.10$  & $936\pm17$   &$4573\pm145$ &$98\pm1$  \\
NGC 7538 IRS1\tablenotemark{f} & warm  & $10.5\pm0.33$  & $1003\pm44$   &$3900\pm267$\tablenotemark{c} &$117\pm5$\tablenotemark{g}  \\
NGC 7538 IRS1\tablenotemark{f} & cold  & $8.78\pm0.13$ & $1503\pm46$   &... &...  \\
\hline
\multicolumn{6}{c}{Low-mass YSOs from \citet{smith2009,smith2015}}\\
\hline
HL Tau     &warm  &$4.47\pm0.06$   &$795\pm80$   &$3500\pm660$ &$85\pm1$ \\
HL Tau     &cold  &$1.07\pm0.02$   &$760\pm80$   &$2670\pm370$ &$74\pm1$ \\
Reipurth 50 &warm  &$10.8\pm0.77$   &$580\pm40$   &$2480\pm200$ &$124\pm9$ \\
Reipurth 50 &cold &$1.98\pm0.16$   &$420\pm30$   &$3470\pm380$ &$76\pm6$ \\
VV CrA(N)   &warm &$7.62\pm0.07$   &$740\pm15$   &$3085\pm440$ &$95\pm1$ \\
VV CrA(N)   &cold &$1.41\pm0.02$   &$1750\pm70$  &$4000\pm630$   &$127\pm2$ \\
\enddata
\tablecomments{\tablenotemark{a} CO temperature component used for ratio. \tablenotemark{b} $^{12}$C$^{16}$O from cold-temperature fit. $^{12}$C$^{18,17}$O lines from single-temperature fit. \tablenotemark{c} $^{12}$C$^{16}$O from warm-temperature fit; $^{12}$C$^{18,17}$O lines from single-temperature fit.; \tablenotemark{d} $^{12}$C$^{16}$O from warm-temperature fit; only high-temperature $^{12}$C$^{18}$O lines are well-constrained. \tablenotemark{e} Cold-temperature C$^{18}$O lines are insufficient to produce a precise ratios. \tablenotemark{f} Combined epochs. \tablenotemark{g} $^{12}$C$^{16}$O from warm-temperature fit; $^{13}$C$^{16}$O lines from single-temperature fit.}

\end{deluxetable*}

\subsection{Derivation of CO column densities and isotope ratios}
Total column densities for each CO isotopologue were derived by rotational analysis as the sum over all level populations, assuming a Boltzmann distribution. The rotational analysis compares the column density for each level, $N_{J}/(2J+1)$, to the energy, $E/k$, of the rotational transition state, $J$. Models consisting of one or two temperatures were chosen to sufficiently capture the observed rotational distribution \citep{Goto2003, smith2009}. For each isotopologue, we initially fit a single temperature model to the high-$J$ ($J>5$) lines. If the low-$J$ data points exceeded the single-temperature fit by $>5\sigma$, an additional low-temperature component was added and the model using the sum of the two temperature components was fit to all available transitions. Errors on total column densities from fits to rotational diagrams were propagated from errors on each individual line, which included errors in optical depth, $\gamma_{\rm intrinsic}$, and $\sim \gamma_{\rm instrumental}$ parameters. 

We note that the rarer isotopologues tend to be moderately cooler (by $\sim$10-30\%, Table \ref{table:t_rots}) for the same target and temperature component, a pattern that was also found in \cite{Goto2003} and \cite{Brittain2005}. This effect may be due to more efficient line cooling as seen in radiative transfer models incorporating escape probabilities \citep{Neufeld93}. Since the rotational ladder is still distributed according to the Boltzmann distribution, the derived total column densities are insensitive to these temperature differences. 

There are other possible scenarios for the observed temperature differences, including optical depth effects and differential extinction between the $K$- and $M$-bands. However, we consider these options to be less likely explanations: potential optical depth effects are mitigated by spectrally resolving the lines, and the source with the highest optical depth (S140 IRS1) has some of the smallest temperature differences between isotopologues. Effects due to differential extinction are expected to be minimal, given the orders-of-magnitude difference between the emitting source and size scales of the absorbing material (Section \ref{sec:individual}).

The oxygen isotope ratios shown in three-isotope space (Figure \ref{fig:fractionation1}) were calculated by combining the warmest temperature component available for all isotopologues in each target. This typically corresponds to the warm gas component, except for Mon R2 IRS2, for which the warmest gas shared by all isotopologues is the cold component. This approach enables the comparing of reservoirs from the same general temperature regime, and also provides the most direct measure of material exposed to high-FUV fields. Further, the higher-temperature components are typically constrained by a greater number of lines, thus resulting in higher-precision column densities.

Investigating oxygen fractionation in three-isotope space utilizes standard delta ($\delta$) notation, where differences in $^{16}$O/$^{18}$O and $^{16}$O/$^{17}$O from local ISM values are shown in $\permil$: e.g., $\delta^{18}\rm O =10^3(^{18} \rm {R_i}/^{18}R_{\rm Local\,ISM})$, where $^{18}\rm{R_i} = \rm ^{18}O/^{16}O_{Sample}$. We assumed local ISM values of $^{16}$O/$^{18}$O = 557 and $^{16}$O/$^{17}$O = 2005 \citep{Wilson1999}.

\section{Results}
\label{sec:results}

\subsection{Molecular column densities and gas temperatures}
Rotational analyses for the MYSOs are shown in the Appendix (Figures \ref{fig:rotational1} and \ref{fig:rotational2}). Integrated rotational temperatures for all isotopologues are listed in Table \ref{table:t_rots}, and derived total column densities and isotope ratios in Table \ref{table:cols}. We distinguish between "warm" and "cold" regimes at 65\,K, which are estimated from the rotational plot of Mon R2 IRS2, where we see a clear break at 65\,K and 15\,K (Figure \ref{fig:rotational1}). We indicate in Table \ref{table:cols} those isotopologue ratios that included a single- and two-temperature abundance.

\subsection{Evidence for mass-independent fractionation in oxygen}
\begin{figure}[ht!]
\includegraphics[width=8.5cm]{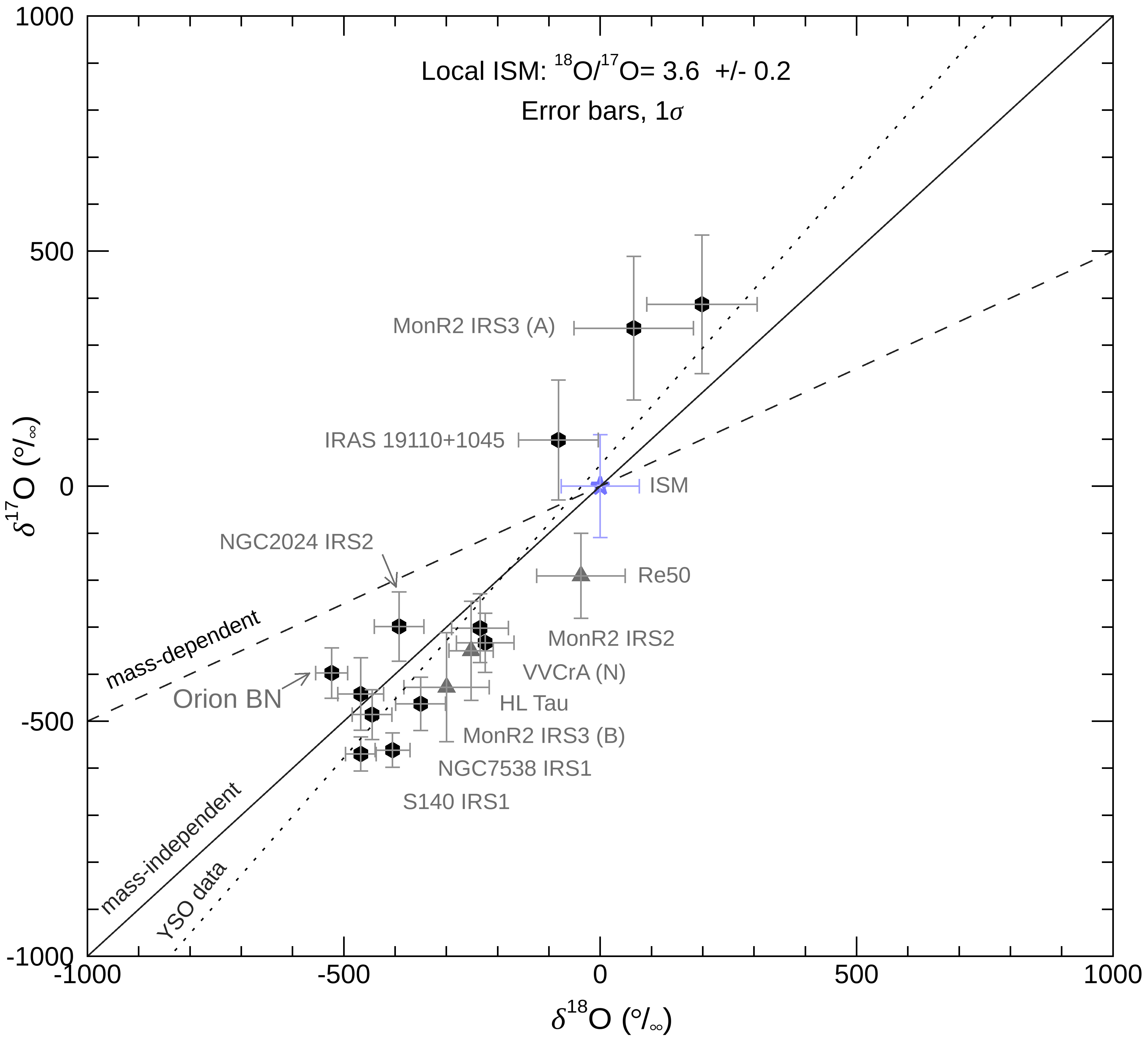}
\caption{Three-isotope plot relative to the interstellar medium. Oxygen values from this study are from the best-constrained (single- or high-temperature) results for each target. Slopes of the linear models are: mass-dependent (dashed), mass-independent (solid), and a fit to the YSO data (dotted) are, 0.5, 1, $1.24\pm0.23$, respectively. The mass-dependent line is ruled out at the 3.3$\sigma$ level. X and Y axes, respectively: $\delta ^{18,17}{\rm O} =10^3(^{18,17}R_i/^{18,17}R_{\rm Local\,ISM})$, where $^{18,17}R_i = \rm [C^{18,17}O]/[C^{16}O]$.}
\label{fig:fractionation1}
\end{figure}

The $\delta^{17,18}$O values for this study are listed in Table \ref{table:oxygen} and plotted in three-isotope space for oxygen in Figure \ref{fig:fractionation1}. We searched for evidence of selective photodissociation of CO in the pre-stellar material traced by the MYSOs, finding spread along a mass-independent line (slope=1), thus signifying selective photodissociation from a single reservoir with approximately local ISM $^{18}$O/$^{17}$O values ($\sim3.6$, \cite{Wilson1999}). We exclude mass-dependent, or chemical, fractionation by comparing the spread with the slope=0.5 line, or scatter, finding $^{16}$O excesses relative to the local ISM in most of the YSOs, and the full sample showing a strong correlation along the mass-independent line through the local ISM value (Pearson correlation, 0.9062; p-value = $3.26\times10^{-6}$). Orthogonal Distance Regression (ODR) yields a slope of $1.24\pm0.23$ ($1\sigma$), rejecting slope=0.5 at $3.3\sigma$.

 \begin{deluxetable}{lll}[ht!]
\tablewidth{0pt}
\tablecaption{$\delta^{17,18}$O for YSOs in Figure \ref{fig:fractionation1}
\label{table:oxygen}}
\tablehead{
\colhead{YSO}   & \colhead{$\delta^{18}$O} & \colhead{$\delta^{17}$O}
}
\tablecolumns{2}
\startdata
Orion BN                     & $-524\pm31$ &$-398\pm54$  \\
NGC 2024 IRS2                & $-392\pm48$ &$-299\pm74$  \\
Mon R2 IRS2 (2019)           & $-225\pm56$ &$-333\pm63$  \\
Mon R2 IRS2 (2021)           & $-234\pm55$ &$-302\pm73$  \\
Mon R2 IRS3 A (2019)         & $+65\pm116$ &$+336\pm153$  \\
Mon R2 IRS3 A (2021)         & $+198\pm108$  &$+387\pm148$  \\
Mon R2 IRS3 B (2019)         & $-350\pm49$ &$-463\pm57$  \\
Mon R2 IRS3 B (2021)         & $-467\pm45$ &$-442\pm77$  \\
IRAS 19110+1045              & $-82\pm78$ &$+98\pm128$  \\
S140 IRS1 (2019)             & $-467\pm30$ &$-570\pm36$  \\
S140 IRS1 (2020)             & $-405\pm34$ &$-562\pm37$  \\
NGC 7538 IRS1                & $-445\pm39$ &$-486\pm53$  \\
HL Tau\tablenotemark{a}      & $-300\pm83$ &$-428\pm116$  \\
Reipurth 50\tablenotemark{a} & $-38\pm86$ &$-191\pm90$  \\
VV CrA(N)\tablenotemark{a}   & $-252\pm43$ &$-350\pm106$  \\ 
\enddata
\tablecomments{$\delta$O values are standardized to local ISM, $^{16}$O/$^{17}$O$=2005\pm155$; $^{16}$O/$^{18}$O$=557\pm30$ \citep{Wilson1999}.\tablenotemark{a}{\cite{smith2015}}}
\end{deluxetable}

\begin{deluxetable}{lllr}[ht!]
\tablewidth{0pt}
\tablecaption{Cloud Velocities
\label{table:vel}}
\tablehead{
\colhead{Source}   & \colhead{$v_{\rm cloud}$} & \colhead{$v_{\rm IR~CO}$} & \colhead{Reference}\\
\colhead{}        & \multicolumn{2}{c}{LSR (km s$^{-1}$)}                         & \colhead{}
}
\tablecolumns{2}
\startdata
Orion BN        & $+8.7$   & $+9.3\pm 0.2$   & 1 \\
NGC 2024 IRS2   & $+10.2$  & $+10.3\pm 0.3$  & 2 \\
Mon R2 IRS2     & $+10.2$  & $+10.3\pm 0.3$  & 3 \\
Mon R2 IRS3A    & $+10.2$  & $+6.5\pm 0.5$   & 3 \\
Mon R2 IRS3B    & $+10.2$  & $+9.8\pm 0.1$   & 3 \\
IRAS 19110+1045 & $+59.2$  & $+55.6\pm 0.3$  & 4 \\
S140 IRS1       & $-7.1$  & $-11.0\pm 0.2$ & 5 \\
NGC 7538 IRS1   & $-57.4$ & $-59.1\pm 0.5$ & 6 \\
\enddata
\tablerefs{1: \citet{Morris16}, 2: \citet{Graf12}, 3: \citet{Trevino-Morales19}, 4: \citet{Cunningham18}, 5: \citet{Dedes10}, 6: \citet{Shuvo21}}     
\end{deluxetable}

\begin{figure}[ht!]
\centering
\includegraphics[width=8.5cm]{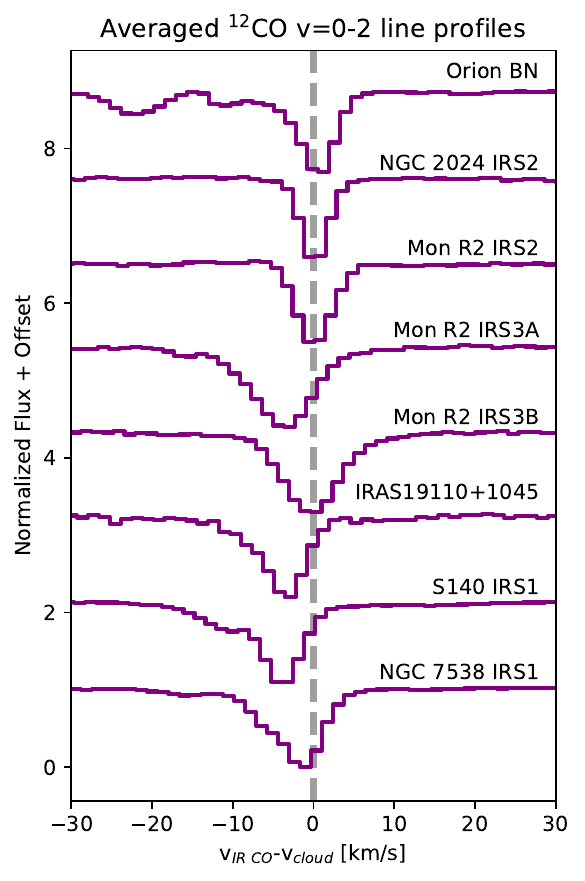}
\caption{Averaged profiles of $^{12}$C$^{16}$O $v=0-2$ lines from $K$-band spectra, referenced to the cloud core systemic velocity $(v_{\rm cloud})$. The velocities of the absorbing gas are small, $|v_{\rm CO}-v_{\rm cloud}|\lesssim 5$\,km\,s$^{-1}$. All residual shifts are blue-ward, indicative of hot core material expanding under thermal and radiation pressure.}
\label{fig:cloud}
\end{figure}

\subsection{Physical scale of oxygen fractionation}
Multiple sightlines in Mon R2 reveal significant variation in oxygen fractionation down to $\sim$1\,000\,au scales. At the 722\,au projected separation between IRS 3A and IRS 3B, [$^{12}$C$^{16}$O]/]$^{12}$C$^{18}$O] and [$^{12}$C$^{16}$O]/[$^{12}$C$^{17}$O] differ by nearly a factor of two, indicating that photoprocessing occurs on small scales as expected for UV wavelengths. Recent models of the environments near MYSOs further indicate that these distances may experience UV fields ranging from $G_0\sim 10^8$-$10^4$ \citep{Anania25}. This is consistent with variation in fractionation at similar scales (few hundred to few thousand au) predicted by models for oxygen photochemistry over UV fields ranging from $G_0=1$-10$^5$ \citep{Lee08}. It is also comparable to the fractionation heterogeneity required to imprint the spread observed in primitive solar system materials \citep{clayton1973, McKeegan2011}.

\subsection{Time variability of the CO gas properties}
We observed multiple epochs for several sightlines. This repetition allows us to both test for reproducibility of our results, as well as set constraints on the magnitude and time scale for variability. Comparing the $\delta^{18}$O and $\delta^{17}$O measurements for all available multiple epochs in Table \ref{table:oxygen} reveals no difference between epochs at the 2$\sigma$ level. Further, a weighted mean difference test for the two epochs for the combined sample, which accounts for the errors, reveals no significant difference ($p=0.6627$). The one potential outlier is the $^{12}$C$^{16}$O absolute column density for S140 IRS1, which has a relative apparent variation of 4$\sigma$ from 2019 to 2020. However, this is insufficient to claim a detection of variability. We conclude that there is no significant evidence for variability between epochs, and that there are no apparent systematic errors between multiple independent observations. The lack of time variability can be understood on basic physical grounds: at the maximum measured velocity of the absorbing material of 5\,km\,s$^{-1}$, molecular cloud structure of only 1\,au in size is probed by transverse motion. This is orders of magnitude less than the expected sightline length of 1000s au. 

\subsection{Location and dynamics of the absorbing gas}
\label{sec:location}
It is not $a$ $priori$ known whether the absorbing CO gas is dynamically associated with the MYSO providing the background continuum, or rather if it traces unrelated foreground cloud gas. Cloud material not associated with a wind, large-scale outflow, or disk is more characteristic of bulk matter available for formation of a later generation of low-mass stars and their disks in the cluster. 

The temperatures we find are characteristic of cloud material at relatively large distances from a luminous YSO. For a target with luminosity $10^4\,L_{\odot}$, equilibrium temperatures of 35-150\,K are attained at distances of 40\,000-1\,000\,au, respectively, for optically thin dust ($T\propto R^{-0.4}$) \citep{vandertak99}. This is comparable to the typical extent of ultracompact HII regions \citep{Hoare07}, suggesting that the CO traces the full range of material exposed to UV radiation from the central MYSO. 

We quantified the assumption that the CO gas providing the isotope ratios is associated with cloud material and not with the MYSO outflow or disk, as suggested by the kinematics and derived gas temperatures. We compared the radial velocities of the CO gas measured by rovibrational absorption, to those of the surrounding low-temperature cloud core, estimated by radio measurements of low-lying rotational molecular lines (e.g., CO, CS, or H$_2$CO) from the literature; these calculations are shown in Table \ref{table:vel}. Velocity differences are $\lesssim 5$\,km\,s$^{-1}$, comparable to known velocity gradients on cloud core scales. Further, the CO absorption tends to be blueshifted relative to the cloud velocity. Low-velocity expansion of irradiated molecular gas is not unusual in MYSO clusters \citep{Benz16, Shuvo21} and has been interpreted as being the result of expanding molecular shells surrounding HII regions created by the intense FUV radiation field from the central source(s) \citep{Rodriguez-Franco98,Mackey15,Gahm22}. The low-$J$ ($<6$) $^{12}$C$^{18}$O line profiles are roughly symmetric and do not show wings that would be indicative of infall or fast outflows in the dynamic MYSO environment (Figure \ref{fig:cloud}). This kinematic signature suggests that the material probed by the CO absorption lines is generally dominated by unbound material potentially available to a subsequent generation of protoplanetary systems around low-mass stars. 

We note the contrast to a recent study of infrared CO absorption toward the MYSOs AFGL 2591 and 2136 from \cite{Barr20}; these sources also show strong absorption lines, but the excitation temperatures are much higher (400-700\,K), and exhibit multiple components with a range of velocities of up to 10\,km\,s$^{-1}$. This may be evidence for disk and outflow components that are not present in our sample of cloud-dominated absorption spectra.

\section{Discussion}
\label{sec:discussion}
\subsection{An inherited origin of mass-independent oxygen fractionation in pre-planetary material}
\label{sec:oxygen}
The discovery of significant {\bf ($>3\sigma$)} $^{16}$O excesses relative to $^{18}$O and $^{17}$O along a mass-independent distribution in the extended environments toward MYSOs near the solar circle has important implications for our understanding of the origin and history of meteoritic material in the solar system. It informs the long-standing debate of whether the measured oxygen fractionation in meteorites originates in the solar nebula, or whether the signature predates the solar system and originates in the massive cluster that also formed the Sun. It is thought that the solar system formed in the presence of nearby massive stars, based on the presence of pre-solar radioisotopic abundances in the solar nebula \citep{Hester04, Looney06}. The presence of selective photodissociation of CO in similar massive star-forming regions, prior to injection into protoplanetary disks, thereby supports an inheritance model for the mass-independent signature in primitive meteorites; CO isotopic signatures are inherited from the parent cloud reservoir where the isotope ratios are modified by the UV field. Inheritance from cloud to disk is further consistent with evidence of Type II supernovae enrichment of the solar nebula \citep{Alexander1999, GounelleMeibom2007, Gounelle2009, Young2011, Tachibana2003}, as well as infall of heterogeneous reservoirs in the solar nebula as recorded in isotopic signatures of primitive solar system materials \citep[e.g.,][]{krot2020, vankooten2024, Tissot2025}. Further, observational evidence of infall in massive molecular clumps across evolutionary stages has been found in NH$_{3}$ absorption lines obtained with SOFIA-GREAT \citep{wyrowski2016}; these observations provide compelling support for a robust delivery mechanism from cloud reservoirs to YSOs.

The sightlines for the YSOs in this study predominantly trace extended cloud material that is not dynamically directly linked to the infrared sources. This is evidenced by the relatively cool gas temperatures (Section \ref{table:t_rots}) and low, blue velocity shifts relative to the parent cloud, indicating that the material traced by CO absorption is likely located in the HII region shell on $>10\,000$\,au scales, rather than as part of the bound envelope (Section \ref{sec:location}).

Chemo-dynamical modeling of the isotopic evolution of CO and H$_{2}$O by \cite{Ciesla26} contradicts the \cite{lyons2005} inference of CO self-shielding in the solar disk, and rather suggests that the uptake of isotopically heavy oxygen water in pebbles in the disk midplane beyond 10\,au from disk-processed material is too slow, accounting for $\delta^{18}$O of only $\sim50\permil$ at 1\,Myr. Thus, they conclude that mass-independent oxygen fractionation measured in the primitive solar system materials cannot be fully explained by photoprocessing in the solar nebula, and an initial isotopic composition of water ice from the parent cloud that is heavy in $^{18}$O and $^{17}$O at the time of disk formation could explain the magnitude of the oxygen isotope ratio spread in the solar nebula. Our results support the latter, where protoplanetary disks inherit isotopic signatures from their parent clouds. 

Further, recent work by \cite{Salyk26} looked oxygen isotope ratios in water observed at $\sim$1\,au in inner disk surfaces around solar-mass stars; they found that the water is often isotopically light -- the opposite of what is expected from models of self-shielding at high disk altitudes \citep{Calahan22}. This suggests that water heavy in $^{18}$O is initially removed from the disk surface by freeze-out and incorporation into pebbles and/or planetesimals. The remaining isotopically light CO then forms isotopically light water by gas-phase synthesis, which proceeds efficiently at temperatures $\gtrsim 300$\,K \citep{Glassgold09}. Alternately, mass-dependent fractionation from ice-gas interactions may also lead to light water \citep{Wang25}. A mass-dependent fractionation line for this material cannot be ruled out, since the JWST observations did not detect H$_2^{17}$O. Consequently, both scenarios remain consistent with the general picture of inheritance from a pre-solar HII region since the JWST observations do not trace the planetesimal-forming reservoir.

\subsection{Carbon fractionation}
While not the main focus of this paper, we report that the [$^{12}$C$^{16}$O]/[$^{13}$C$^{16}$O] ratios for every sightline (Table \ref{table:cols}) exhibit a wide range from $\sim60$ to upwards of 130. As the MYSOs have similar Galactocentric radii, we can exclude a decreasing $^{12}$C/$^{13}$C gradient toward the Galactic center \citep{Prantzos1996, milam2005} as having an effect on the carbon isotopes.

These results are consistent with, though not definitive of, selective photodissociation from a standard reservoir with [$^{12}$C$^{16}$O]/[$^{13}$C$^{16}$O]$\sim65$, and with previous observations of CO fractionation in diffuse ISM sightlines \citep{Langer84, Federman03}. Another scenario is preferential fractionation from the ice reservoir due to binding-energy differences in $^{12}$CO and $^{13}$CO \citep{smith2015, smithl2021}. However, the MYSO sight-lines do not show strong CO ice bands, suggesting that the ice reservoir is too small to lead to significant ice-gas fractionation.

Carbon isotopologues of CO were previously observed toward Mon R2 IRS3 by \cite{Goto2003}, using the Subaru telescope at $R\sim23\,000$. Their observations of $^{12}$CO and $^{13}$CO revealed a somewhat higher ratio of [$^{12}$CO]/[$^{13}$CO]$=158$, but did not report an error. Further, it is not clear which component of Mon R2 IRS3 binary they observed, and their lower spectral resolving power required the use of a curve-of-growth technique to measure the intrinsic line width. Thus, we cannot make a quantitative comparison to our new measurement.

\subsection{Implications from Orion BN}
Among our data set, Orion BN is unique in that it is a runaway star (Section \ref{sec:bn}). Potentially related to this property, it is the only MYSO displaying a single temperature distribution of warm gas extending to higher energy levels (Figure \ref{fig:rotational2}). Since runaway stars have moved a larger distance relative to their birth environment than a median star, their sightlines likely trace more pristine cloud gas separated from the original cluster environment. Our finding of a single warm reservoir of molecular cloud gas toward Orion BN is consistent with this idea of a more homogeneous reservoir unbound to the local MYSO environment, which could potentially heat the CO to the warmer end of cold ISM temperatures ($\sim100$-$150$ K). 

A large fraction ($10$-$25\%$) of massive OB stars are ejected runaways \citep{Andersson2020, Carretero2023}. Thus, additional high-resolution infrared spectroscopy of these high-velocity YSOs would add valuable context to molecular reservoirs that have been processed by MYSO-generated FUV fields, both near and far from the YSO origin.

The $^{12}$C$^{16}$O and $^{13}$C$^{16}$O column densities and temperatures we find for Orion BN are consistent with previous work on the $\sim8$ km s$^{-1}$ spectral component, observed at lower spectral resolution ($\sim7$ km s$^{-1}$). Recent ALMA observations of rotational CH$_{3}$OH lines do not show significant fractionation in $^{16}$O/$^{17,18}$O relative to the local ISM, with canonical $^{18}$O/$^{17}$O \citep{Watanabe2026}. This further supports our inference that CO, being subjected to isotope-specific photodissociation, is a more accurate depiction of the effects of CO self-shielding on the oxygen reservoir, and which would be masked in observations of other molecules.

\section{Conclusions}

We present high-resolution ($R\sim78\,000$-$88\,000$) near-infrared spectroscopy of CO isotopologues toward 8 massive YSOs ($M_*>8\,M_{\odot}$, $L_*>10^3\,L_{\odot}$) using IRTF-iSHELL. Our main findings are the following:

\begin{enumerate}
\item Most of our MYSOs individually exhibit mass-independent oxygen fractionation with significant ($>3\sigma$) $^{16}$O excesses relative to $^{18}$O and $^{17}$O, compared to the ISM. Orthogonal Distance Regression yields a slope of $1.24\pm0.23$ in three-isotope space, rejecting mass-dependent fractionation (slope=0.5) at $3.3\sigma$ confidence. This signature is consistent with selective CO photodissociation (CO self-shielding).

\item Gas temperatures (15-200\,K) and kinematics indicate that the absorbing material traces extended molecular cloud and HII region shells at distances $\gtrsim10^4$\,au from the central YSOs, rather than bound circumstellar envelopes or disk material. Velocity offsets from cloud systemic velocities are small ($|v_{\rm CO}-v_{\rm cloud}|\lesssim 5$\,km\,s$^{-1}$) and systematically blueshifted, consistent with expanding photodissociation region shells.

\item Multiple observing epochs spanning 1-2 years for targets in this data set show no significant temporal variability in isotope ratios (weighted mean difference $p=0.66$), confirming measurement reproducibility and indicating stable sightline chemistry on these timescales.

\item The Mon R2 IRS3 binary system (722\,au projected separation) exhibits factor-of-two variations in oxygen isotope ratios, suggesting that photoprocessing can occur on scales of $\sim10^3$\,au, and further that gravitationally bound stars can follow disparate chemical pathways. This spatial heterogeneity is comparable to the isotopic spread observed in primitive meteorites.

\item We find [$^{12}$C$^{16}$O]/[$^{13}$C$^{16}$O]$=60$-$130$, consistent with, though not definitive of, selective photodissociation from a standard local ISM reservoir (ratio$=65$).

\item The runaway star Orion BN uniquely displays a single-component warm gas distribution extending to high excitation, potentially tracing more homogeneous pristine cloud gas separated from its birth-cluster environment.

\end{enumerate}

This study demonstrates that mass-independent oxygen fractionation of CO occurs in the extended environments of massive star-forming regions, consistent with CO self-shielding. This material is available to be inherited by subsequent generations of protoplanetary systems. Our results support models proposing that the oxygen isotope signatures observed in primitive meteorites originated in pre-solar molecular cloud material processed by UV radiation from nearby massive stars, rather than being generated exclusively within the solar nebula. Our observations are further consistent with scenarios in which the Sun formed in a massive stellar cluster, where both short-lived radioisotope enrichment and oxygen isotope fractionation originated from the cluster environment. The spatial heterogeneity of oxygen fractionation on $\sim10^3$\,au scales in massive star-forming regions provides a plausible mechanism for generating the isotopic diversity observed among different solar system reservoirs.

\begin{acknowledgments}
The authors thank the anonymous referee for a thoughtful and constructive review that improved our paper. This work was supported by the NASA Emerging Worlds program (NNX17AE34G). Observations were taken on Maunakea while Smith was a Visiting Astronomer at the NASA Infrared Telescope Facility, which is operated by the University of Hawaii under contract 80HQTR24DA010 with the National Aeronautics and Space Administration. A part of this research was carried out at the Jet Propulsion Laboratory, California Institute of Technology, under a contract with the National Aeronautics and Space Administration (80NM0018D0004). Claude Sonnet 4.5 was used to generate Python scripts for Figures and \ref{fig:cloud}, \ref{fig:spectra1}, and \ref{fig:spectra2}. All AI-assisted code has been thoroughly reviewed by the authors for accuracy.
\end{acknowledgments}

\vspace{5mm}
\facilities{IRTF(ISHELL)}

\software{IDL Astrolib, Python numpy/scipy/astropy}

\bibliographystyle{aasjournal}
\bibliography{smith2024}{}

\appendix

\section{Spectra}
\begin{figure*}[ht!]
\centering
\includegraphics[width=0.99\linewidth]{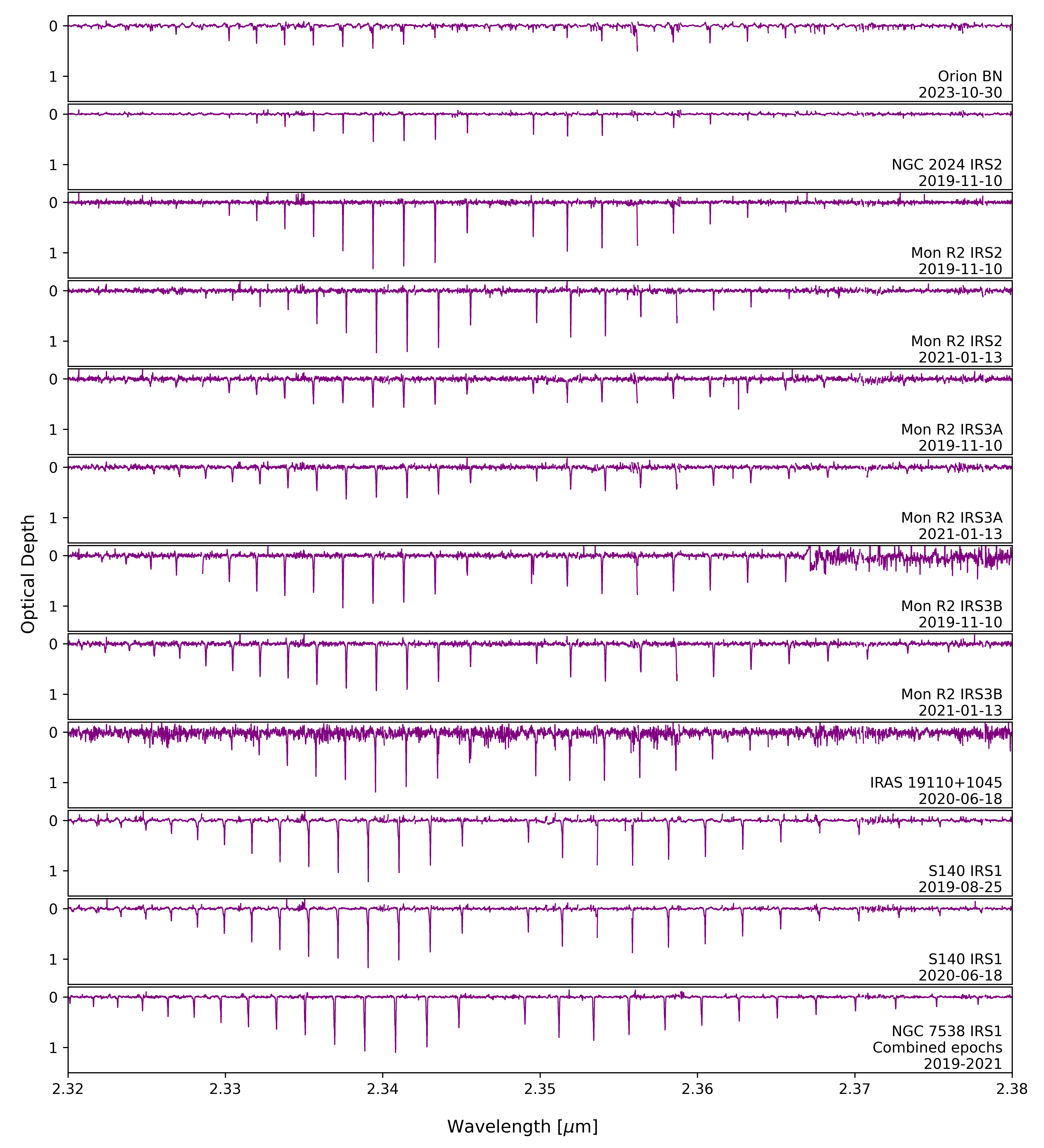}
\caption{$K$-band optical depth spectra for each MYSO observation, and combined epochs for NGC 7538 IRS1. The continuum effectively removes both broad emission from CO bandhead emission in the $K$-band, which preserving the narrow absorption lines.}
\label{fig:spectra1}
\end{figure*}

\begin{figure*}[ht!]
\centering
\includegraphics[width=0.99\linewidth]{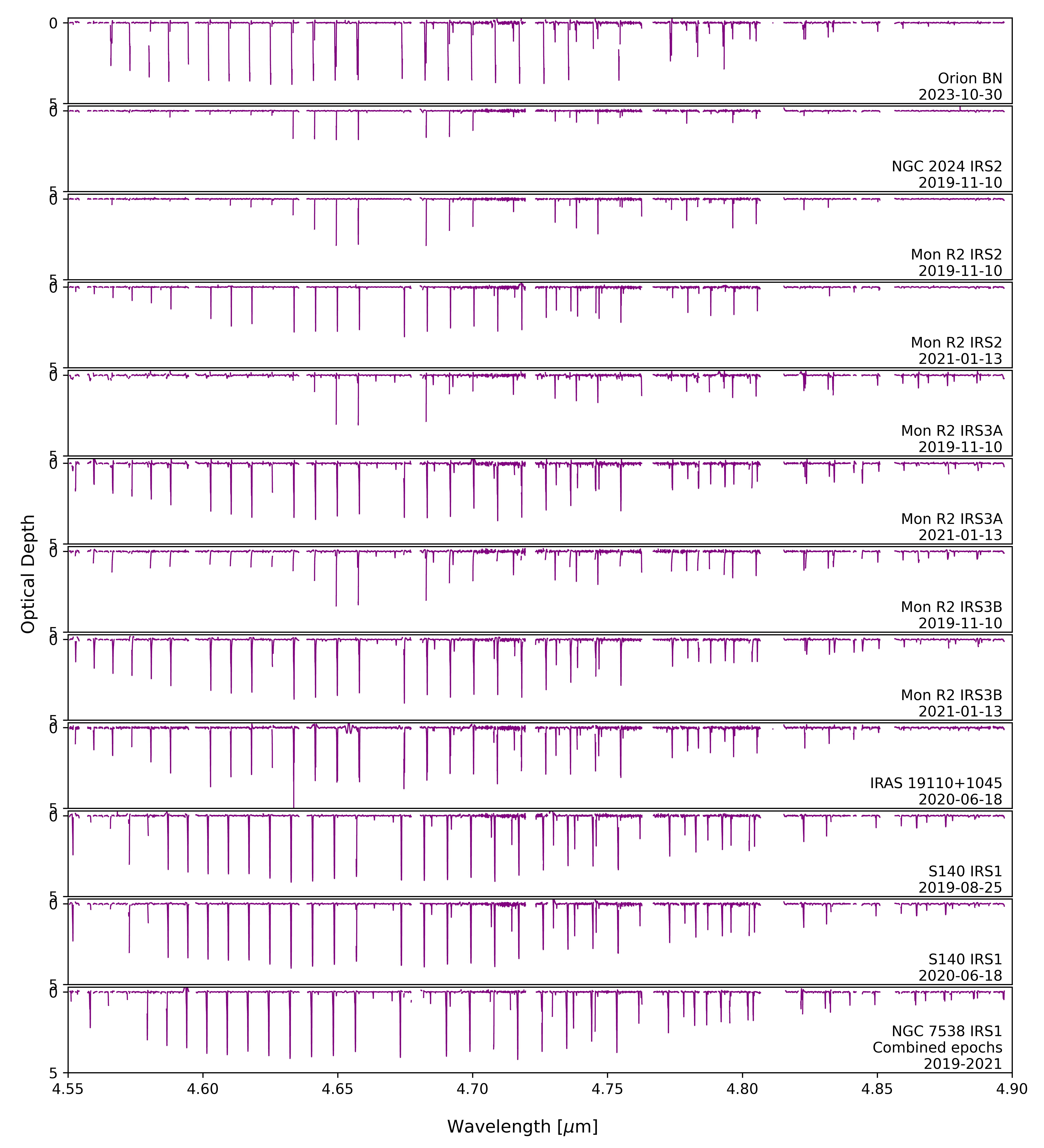}
\caption{$M$-band optical depth spectra for one epoch for each MYSO observation, and combined epochs for NGC 7538 IRS1. The continuum is determined as described in Fig. \ref{fig:spectra1}. In the $M$-band, the continuum removes any CO ice band at 4.67\,$\mu$m, which is weakly present in some sightlines.}
\label{fig:spectra2}
\end{figure*}

Figures \ref{fig:spectra1} and \ref{fig:spectra2} present the full $K$- and $M$-band spectra in optical depth for the full MYSO sample. The continuum, $C_{\nu}$, is estimated using {\tt ctool} \citep{Pontoppidan26}, and the optical depth determined as $\tau=-\ln(F_{\nu}/C_{\nu})$. 

\section{Rotation diagrams}

\begin{figure*}[ht]
\centering
\includegraphics[width=0.8\linewidth]{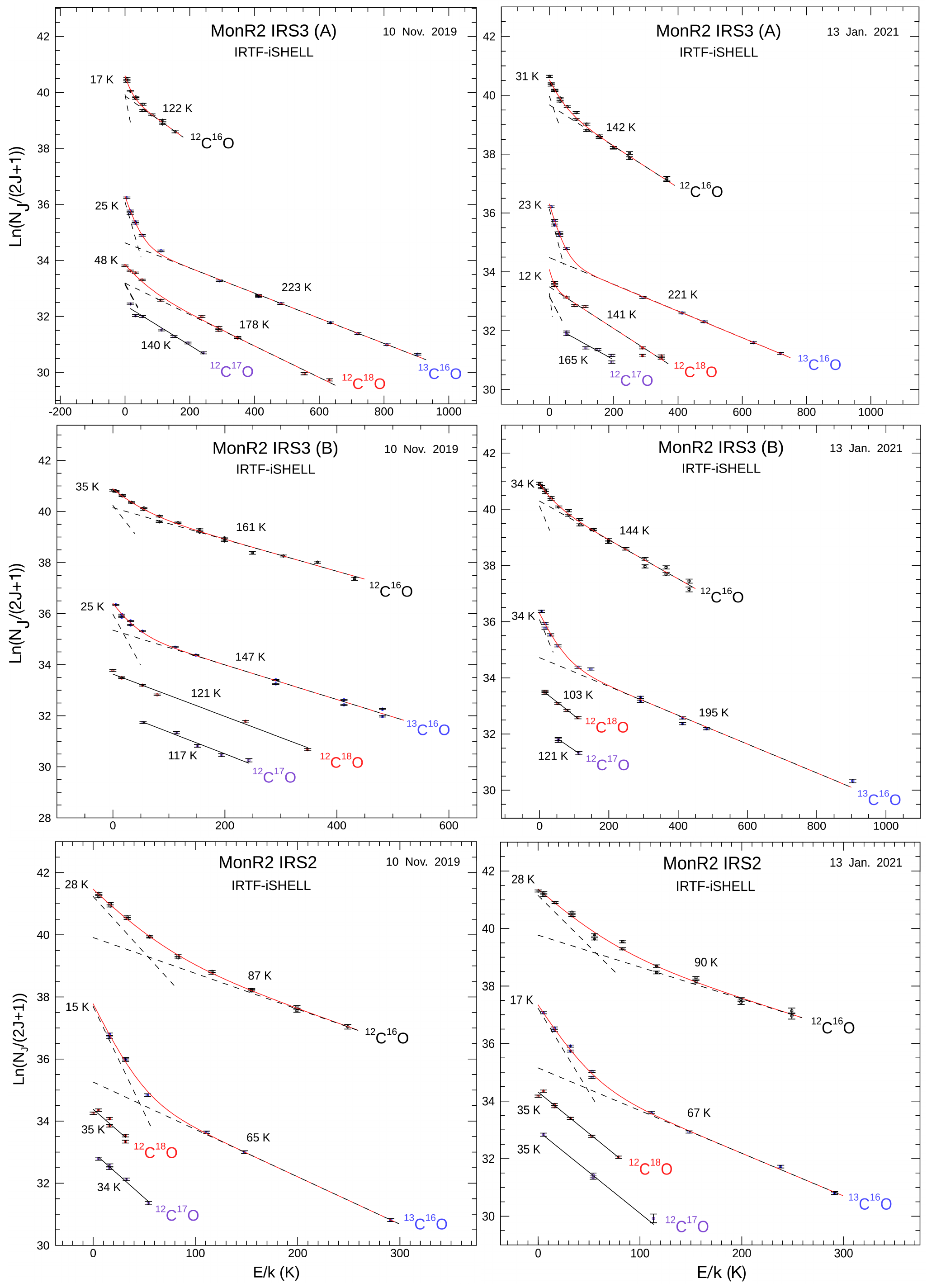}
\caption{Rotational analyses for the MYSOs in the Monoceros cloud: Mon R2 IRS3 (A,B) and Mon R2 IRS2, with two epochs for each target. $E_{J}$ is the energy of the $J^{th}$ rotational state above the ground rotational state and $k$ is the Boltzmann constant.}
\label{fig:rotational1}
\end{figure*}

\begin{figure*}[ht]
\centering
\includegraphics[width=0.8\linewidth]{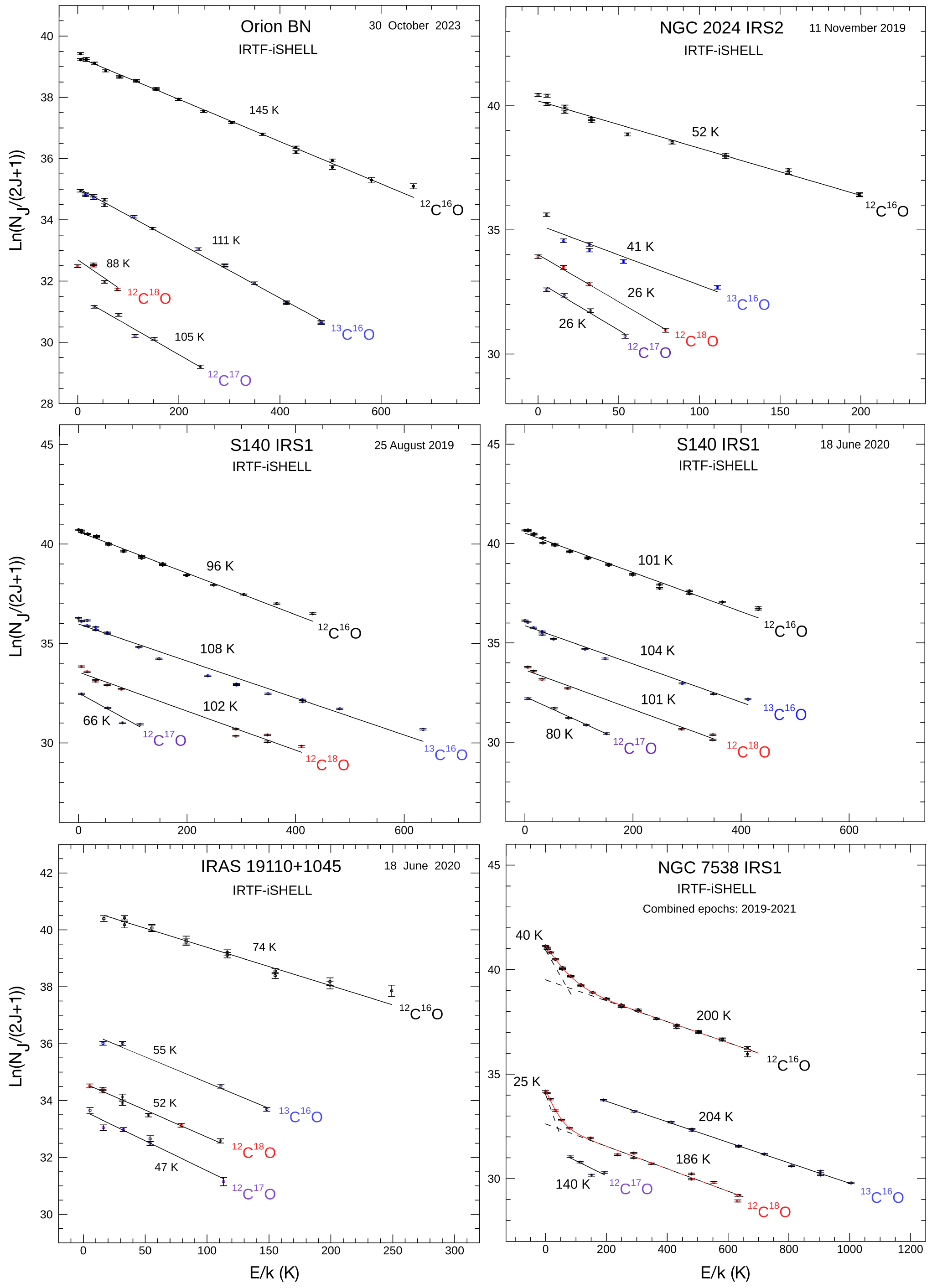}
\caption{Rotational analyses for Orion BN (one epoch), NGC 2024 IRS2 (one epoch), S140 IRS1 (2 epochs), and NGC 7538 IRS 1 (combined epochs). See Figure \ref{fig:rotational1} for plotting details.}
\label{fig:rotational2}
\end{figure*}

Figures \ref{fig:rotational1} and \ref{fig:rotational2} show rotational diagrams and fits for the MYSO sample. Single- or two-temperature simultaneous fits were chosen per the data distribution for each isotopologue. Following the Boltzmann distribution, warm and cool temperatures were used to derive the total column densities for each molecule. Error bars are 1$\sigma$ propagated from the Gaussian fits.

\end{document}